# One Nervous Kernel, One Body: A Neural Regime-Switching Optimizer with State-Variable Dynamical Order

Xu He, *Graduate Student Member, IEEE*, Xiaolin Meng, Youdong Zhang, *Graduate Student Member, IEEE*, Xiangdong An, Jingnan Liu

***Abstract*—The 21st century is regarded as the century of brain, yet meta-optimization has barely drawn on neurodynamics, the explicit mathematical language of modelling brain intelligence. Our previous work took a mechanism-level step, transplanting a testable neural mechanism onto two established motion kernels. This work lets the kernel itself grow: in a unified master equation, inertial mass becomes a state variable rather than a design constant, and first-order oscillation and second-order inertia form two switchable dynamical regimes governing exploration and refinement. Switching is triggered endogenously by the search’s dispersion, all time scales derive from kernel eigenvalue analysis, and escape events are partitioned by phase. The resulting NeRSO (Neural Regime-Switching Optimizer) gives three lines of evidence on the CEC2022 benchmark. Performance: versus the phenomenological representative NPDOA, it attains 3.5× the accuracy coverage, needs 20% of the wall-clock time at equal accuracy, and sits on the accuracy-efficiency frontier. Necessity: the no-free-lunch (NFL) theorem precludes a universally dominant single static kernel, and none passes both deep and rugged landscapes, a 15-order-of-magnitude gap. Testability: the value of an escape channel is priced by its phase, design inferences from pricing are confirmed by controlled experiments, and the switching time, a falsifiable prediction, varies continuously with landscape from 1.3%-95.5% of budget, against a fixed 60%. NeRSO is the first kernel-level instance of neurodynamics-inspired metaheuristic optimization. GitHub link: https://github.com/BINUCOE/NeRSO.**

## I. INTRODUCTION

THE brain is a computational marvel of evolution: out of opaque biological matter emerges complex intelligence. It is therefore the most natural object of simulation for intelligent computing, provided that an appropriate mathematical language is available. Neurodynamics is precisely such a language: it describes the activity of neuronal populations with differential equations, giving an explicit and computable account of how intelligence arises in the brain [1], [2], with which parts of the brain’s cognition and decision-making can already be modeled, analyzed, and predicted.

Nature-inspired algorithm design is a long-standing tradition in metaheuristic optimization, yet it has engaged nature mostly at the level of behavior and phenomena, while inquiry into the deep mechanisms of natural intelligence remains scarce. Metaheuristic optimization with neurodynamics at its kernel is, to our knowledge, nearly absent from the open literature, a gap that deserves attention now that brain science and brain-inspired intelligence receive unprecedented attention [3]-[5]. Whether this path is viable depends not on declarations but on testable results, and this paper and our previous work are initial explorations held to that discipline.

Brain-inspired attempts are no strangers to the optimization literature. Brain storm optimization (BSO) [6] and human mental search (HMS) [7] pioneered the field, yet their inspiration is drawn mostly from macroscopic phenomena of brain function. The Neural Population Dynamics Optimization Algorithm (NPDOA) [8] comes closest to this gap and is a commendable representative, yet its borrowing stays at the level of phenomenological metaphor modeling of attractor dynamics. Neurodynamics holds a deeper reserve, differential-equation-level mechanisms with quantitatively testable correspondences to optimization quantities, and introducing this layer into the design kernel of optimization algorithms remains an open problem, which this paper takes up.

Amid wide discussions of metaphor-driven innovation [9]-[11], we impose on ourselves a constraint: every mechanism we borrow has a clear mathematical provenance, and every claim it yields is experimentally testable, rather than merely a new name. Along this line, our recent study took one such step [12], transplanting a testable neural mechanism, the slow adaptation channel, onto two established motion kernels, the inertial kernel of particle swarm optimization (PSO) and the oscillatory kernel of the sine cosine algorithm (SCA), which yielded AD-PSO and AD-SCA with improved performance and analytically tractable dynamics.

This paper advances the path from the component transplantation of that work to kernel growth: in a unified master equation, the inertial mass $m$ changes from a design constant into a state variable of the dynamical regime, so that neural content enters the equation itself, forming the algorithm’s temporal organization, stochastic amplitudes, phase gating, and dynamical order. The two originally foreign kernels of [12] are retained as two switchable dynamical regimes of the same organism. Table I contrasts the two

This work was supported by the Natural Science Foundation of Jiangsu Province under Grant No. BK20243064. Xu He receives support from the Postgraduate Research & Practice Innovation Program of Jiangsu Province under Grant No. SJCX24_0067 and SEU Innovation Capability Enhancement Plan for Doctoral Students under Grant No. CXJH_SEU 24204.

(*Corresponding author: Xiaolin Meng*)

Jingnan Liu is with the Research Center of Satellite Navigation and Positioning Technology, Wuhan University, Wuhan, China.

All other authors are with the School of Instrument Science and Engineering, the China-UK Research Centre on Intelligent Mobility, State Key Laboratory of Comprehensive PNT Network and Equipment Technology, Southeast University, Nanjing 210096, China (e-mail: xiaolin_meng@seu.edu.cn).

Xiaolin Meng is also with the Faculty of Engineering, Imperial College London, London SW7 2AZ, UK.

Color versions of one or more of the figures in this article are available online at http://ieeexplore.ieee.org

generations. By a dynamical regime we mean the configuration the motion kernel assumes at a given instant, hereafter a “phase”, denoted L phase (first order) and H phase (second order).

This gives rise to the central question: when this body is to switch from one motion configuration to another, who decides the timing? The transplantation paradigm offers no endogenous answer: a foreign kernel has no state of its own to be read, and switching can only follow a preset schedule, for example at a set fraction of the evaluation budget. Under kernel growth, by contrast, the question admits an endogenous answer: the search's own dispersion trajectory is the physiological signal, and the residence statistics of the slow adaptation channel supply the time scales, so that the assignment of switching timing is no longer a matter of engineering tuning but a falsifiable scientific prediction. There is no free lunch (NFL) [13]: no single static kernel is universally dominant by theory. The question is not whether to switch, but who holds the authority over switching.

The above configuration forms our algorithm, NeRSO (Neural Regime-Switching Optimizer), an original exploration at the intersection of computational neuroscience and metaheuristic optimization. On the CEC2022 benchmark [14], NeRSO comprehensively surpasses NPDOA [8], the representative of phenomenological metaphor modeling, and outperforms both predecessors in accuracy coverage and wall-clock efficiency. Four contributions follow, each backed by experimental evidence.

(1) Path and theory. The configuration of the motion kernel advances from foreign transplantation to neural generation: all temporal structures within the kernel (the residence period of the adaptation channel and the minimum residence of the switching criterion) derive from eigenvalue analysis of excitatory-inhibitory (E-I) population dynamics, fixed before the experiments and therefore testable. On the CEC2022 benchmark, the residence period derived from the switching criterion matches the measured stagnation length (median 96.0 generations versus 95.8 derived, over about 104,000 firing events), quantitative support for the claim that time scales are generated by the kernel itself.

(2) Algorithm and performance. The two phases inherit the controlled comparison of [12], a “one system, two bodies” dual of AD-PSO and AD-SCA that NeRSO unifies into a single body. On the full CEC2022 benchmark, the accuracy coverage is 3.5× that of NPDOA with 20% of the wall-clock time at equal accuracy, both predecessors are dominated in coverage (7 to 5 and 7 to 6), and the per-cell Wilcoxon tallies read 19/5/0 against AD-SCA and 6/5/13 against AD-PSO, the latter concentrated in the comfort zone of its designed landscape.

(3) A testable paradigm. The switching timing is registered as a testable prediction before the experiments: under one set of criteria and parameters, it varies continuously with problem characteristics between 1.3% and 95.5% of the evaluation budget, whereas the control with switching forced at a fixed ratio stays at 60%, two distributions distinguishable at the mechanism level. Component prices are likewise testable: ablations show that escape channels bear load only in the exploration phase, and the trigger’s misjudgments on two cells are recorded together with their costs.

(4) An open baseline. The implementation of NeRSO and all experimental data are released with the paper: every ablation variant is a construction-parameter switch of the same implementation, open for the community to reproduce, verify, and build upon (https://github.com/BINUCOE/NeRSO).

*Outline.* Section II reviews related work, Section III presents the method with the stability analysis and the design audit, Section IV reports the experiments, Section V discusses the results, and Section VI concludes.

## II. Related Work

This section reviews related work along two threads: how non-neurodynamic schemes divide exploration from exploitation, and how far neurodynamics and brain-inspired methods have gone along this path. Their intersection marks the position of this paper: answering the division-of-labor question with an endogenous neurodynamic kernel.

### *A. Exploration-Exploitation Division Beyond Neurodynamics*

The division of labor between exploration and exploitation is one of the fundamental problems in metaheuristic optimization [15], and its engineering realization takes two forms: scheduling along the time axis (when to weaken exploration) and division of labor at the mechanism level (which operator carries out exploration).

Scheduling along the time axis is the mainstream answer. Inertia weight annealing [16] pioneered this form, with dynamic variants still evolving [17]. Adaptive parameter control [18] fine-tunes the schedule according to the population state, and reinforcement learning can learn scheduling policies from feedback [19]. Multi-strategy hybrids combine several schedules at the algorithm level, as in the cooperation of differential evolution (DE) and PSO with dynamic strategies [20]. In all these works, the scheduling signals come from the iteration number, the budget fraction, or a learned policy, never from the state of the motion kernel at the time.

Switching at the kernel and operator levels provides a second answer. Nenavath et al. [21] let the SCA and PSO kernels share the evaluation budget in a cooperative hybrid, and AdapSCA-PSO [22] switches between them adaptively with iterations. iStratDE [23] replaces feedback-based adaptation with strategy diversity at the individual level, and reinforcement learning has also been introduced into operator selection through success feedback [19]. The latter is an endogenous signal worth noting, yet the timing of switching from a first-order to a second-order kernel is still decided by a preset schedule in all these schemes.

TABLE I
From Adaptation to a Host Kernel to Growth of the Kernel Itself

| | Predecessor [12] (AD-PSO & AD-SCA) | This work (NeRSO) |
| --- | --- | --- |
| Neural content | a slow controller wrapped around two foreign motion kernels | the kernel’s own organization, grown inside the master equation |
| Design philosophy | one system, two bodies: the kernel’s order is the controlled variable | one kernel, two phases: the switching timing is the endogenous variable |
| Time scales | set by hand | generated by the kernel itself |
| Switching timing | does not arise: two separate algorithms | decided by the search’s own dispersion |
| Source | neural mass model family; the slow adaptation channel and the master-equation form | neural mass model family; adds E-I population dynamics and homeostasis |

Beyond this level, a separate category borrows the inspiration from phenomenological descriptions of brain function: BSO [6] with hosts of variants [24], from the clustering and divergence of brainstorming, and HMS [7] from the undulating process of mental search. These are examples of brain inspiration rather than of neurodynamics proper, as the mechanisms involve no dynamical equations of neuronal populations.

In summary, adaptation at the parameter and operator levels is mature, but the switching of dynamical order is still entirely determined by preset schedules. Whether the decision authority can be endogenous has not been raised in non-neural schemes. To answer it endogenously, the kernel itself must possess a readable state, and this is precisely where neurodynamic schemes can potentially contribute.

### *B. Neurodynamics and Brain-Inspired Optimization*

The combination of neurodynamics with optimization algorithms takes two forms. In the first, dynamics serves as the solver, as in the Hopfield network mapping combinatorial optimization onto the relaxation of an energy function [25], a different research tradition not considered here. In the second, dynamics serves as a design inspiration, which is the subject below. To keep the term borrowing depth consistent, we adopt a working definition: by neurodynamics we mean the family of mathematical models that characterize the activity of neuronal populations with ordinary differential equations. Their states are population activity variables, their evolution is prescribed by the equations, and every quantity can be written out explicitly and tested experimentally, in contrast to conceptual metaphors inspired by brain function.

The recently reported NPDOA [8] drives convergence with attractor tendency, maintains diversity with coupled perturbations, and mediates the communication between the two through information projection. Its improved version INPDOA [26] has been applied to medical prognosis modeling, and the lineage is still growing. Measured against the working definition, such borrowing represents the phenomenological level of this lineage: attractors and coupling are genuine dynamical concepts, but they have not become deep computational models or testable neural mappings.

Our previous work [12] pushed the borrowing to the mechanism level: the slow adaptation channel is defined by the leaky integrate-and-fire (LIF) equation with explicit spike-frequency adaptation (SFA) [27], [28], yielding two central laws and seven quantitatively testable predictions, with the strong wording of one law registered as a partial falsification. There the channel was loaded item by item onto two foreign motion kernels, making the dynamical order the only controlled variable and isolating how the channel value and the optimal rhythm vary with the kernel, yet the kernels remained foreign and the neural content lived outside the equation. The two generations differ in the internalization of the comparison structure: [12] placed it between two algorithms, AD-PSO and AD-SCA, as “one system, two bodies”, whereas this paper folds it into one body as “one kernel, two phases”, advancing the borrowing depth from the channel level to the kernel level. Table II situates this lineage.

To our knowledge, no work in the open literature has reached a neurodynamics kernel-level borrowing depth, made neural content constitute the organization of the kernel, and had all of its claims quantitatively testable.

## III. METHODOLOGY

To switch between exploration and exploitation, an optimizer must answer two questions: in what way the kernel accommodates both kinds of dynamics, and what determines the timing of the switch. The rest of this section follows this chain: Section III-A builds the “one kernel, two phases” configuration, Section III-B shows how neural states generate the kernel’s time scales, amplitudes, and gating, Section III-C makes the decision authority endogenous, and Section III-D audits every design decision. All time scales and stability conclusions are given in closed form.

### *A. The Body: One Kernel, Two Phases*

The conflict between exploration and exploitation is, in the final analysis, a conflict in the order of the motion equation. A first-order kernel has no velocity memory and breaks out through oscillation, excelling on rugged landscapes. A second-order kernel retains velocity memory and converges spirally, excelling at deep convergence. The common practice is to freeze each of the two kernels into a separate algorithm and then trade them off. The problem addressed in this paper demands one step further: the same body moves in two ways.

The motion kernel is written as a unified master equation:

$$m(t)x'' + \gamma x' = -\nabla V(x, x^*) + F_{osc}(x, x^*, t) + \xi_{kick} + \eta \quad (1)$$

The notation of the equation follows that of the neural mass model family [1], [2]. Here, $x$ is the particle position and $x^*$ the local attractor. $-\nabla V$ is the restoring force pointing toward the local attractor, $F_{osc}$ the multiplicative periodic forcing, namely the oscillatory carrier term, and $\xi_{kick}$ the threshold escape driven by the slow adaptation channel. $\eta$ is the stochastic fluctuation, and $\gamma$ is the damping, which is absorbed into the update coefficients after discretization. The semantics of the first four terms follow the kernel structure analysis of [12].

TABLE II
LINEAGE OF NEURODYNAMICS-INSPIRED META-OPTIMIZATION: BORROWING DEPTH, MOTION-CORE ORIGIN, AND TESTABILITY

| Work | Borrowing depth | Motion-kernel origin | Testability |
| --- | --- | --- | --- |
| NPDOA [8] | Phenomenological: attractor tendency/coupled perturbation/information projection | Foreign mathematical operators named after neural concepts | No quantitative predictions reported |
| AD-PSO/AD-SCA (Ours) [12] | Mechanism level: SFA channel (explicit LIF equation) | Foreign kernels (PSO/SCA) retained as-is | Falsifiable laws and quantitative predictions from the borrowed mechanism, with one law-level wording registered as a partial falsification |
| NeRSO<br>(This Work) | Kernel level: kernel organization generated by E-I population equations, inertial mass a state variable | Neurally generated: two foreign bodies internalized as “one kernel, two phases” | Switching timing a falsifiable prediction, differentiating with landscape (Section IV-D), every component priced by ablation (Section IV-C) |

This paper makes two changes: the identity of the inertial mass $m$, and the on-off control of the stochastic fluctuation η by the phase, each presented below.

The inertial mass $m(t) \in \{0, 1\}$ borrows its notation from the mass term of neural mass models, but its meaning in this paper is defined by the order of memory: with $m = 0$ the second-order term vanishes and the equation degenerates into first-order oscillatory dynamics, and with $m = 1$ it is second-order inertial dynamics. Whereas $m$ was a design constant in [12], with the two values corresponding to two algorithms, this paper turns it into a state variable that takes values along the search trajectory. The first and second orders thereby become two phases of the same kernel, the L phase (the first-order oscillatory phase) and the H phase (the second-order inertial phase).

The discrete update of the L phase is:

$$x_{t+1} = x_t + a \cdot \delta_t \cdot s_t \cdot |r_2 \cdot x_t - \ell| + c \cdot (\ell - x_t) + \sigma_t \cdot \xi_t \quad (2)$$

Where, $\ell$ is the historically best position within the ring-topology neighborhood. $s_t$ takes $sin(\varphi_t)$ or $cos(\varphi_t)$ with equal probability, with $\varphi_t$ uniformly distributed on $[0, 2\pi)$. The coefficient $r_2$ is uniform on [0, 1), and $\delta_t = 1 - t/T_{max}$ is the linear annealing. The amplitude bound $a = 1.2$ and the restoring coefficient $c = 0.25$ are fixed by a stability analysis of the carrier structure: because the oscillation term $|r_2 \cdot x_t - \ell|$ carries a component proportional to $|\ell|$, the displacement about a fixed attractor admits a bounded steady spread of about $1.1|\ell|$ at the working point instead of collapsing onto it, which is exactly the exploration character of the first-order kernel. The restoring term prevents drift, the linear annealing $\delta_t$ drives the carrier amplitude to zero so that the terminal generations contract onto the attractor, and the boundary truncation confines the excursion, so the spread stays bounded over the entire schedule. The last term is the stochastic forcing: $\xi_t$ is a standard Gaussian variable, and the forcing amplitude is $\sigma_t = \sigma_0 \cdot \sigma_e \cdot A_t$, where $\sigma_0$ =0.05 is a proportionality constant, $\sigma_e$ is taken from the population dispersion (subject to a floor value to prevent degeneracy), and $A_t$ is the amplitude shaped in real time by the E-I state (Eq. 5).

The H phase retains velocity memory:

$$x_{t+1} = x_t + w \cdot v_t + r_1 \cdot (p - x_t) + r_2 \cdot (\ell - x_t) \quad (3)$$

Where, $p$ is the personal best, and $r_1$ and $r_2$ are both uniform coefficients on [0, 1). The velocity memory coefficient $w = 0.7$ makes the kernel an underdamped spiral sink in the mean-field sense: the characteristic root modulus is $\sqrt{w} \approx 0.837$, so the trajectory decays by about 16% per step while winding around the attractor by about 65°, achieving convergence and encirclement at once. The displacement-term coefficient and the mean stochastic stiffness are set to 1.0, and the range of the stochastic stiffness, (0, 2), lies entirely within the mean-field stability domain (0, 3.4). Unlike the L phase, the H phase closes the noise channel: the refinement phase needs no exploratory perturbation, and the ablation pricing of this decision is given in Section IV-C. The velocity memory is cleared to zero upon entering the H phase, while the neural states and the slow-adaptation accumulator evolve across phases without reset (Section III-B).

The H phase satisfies the Jury criterion with characteristic root modulus $\sqrt{0.7} < 1$; the L phase is bounded rather than contracting, its spread confined by the restoring term, the annealing, and the boundary truncation. The biological reference for the phase switching is the gait-transition gating of central pattern generators (CPG) [29], [30], in which the same neural circuit switches between different locomotion modes. We do not claim to reproduce a CPG, and the mapping is registered as a functional analogy.

The switching is one-way: a single run undergoes at most one phase transition and thereafter resides in the H phase, so the trajectory is piecewise stable. Switching back was considered and rejected: an intervention inside the H phase raises the dispersion, which the back-switching criterion misreads as a collapse failure, and the system would sustain a self-excited limit cycle between the two phases. One-way switching is adopted. The limit-cycle analysis and the boundary discussion of the two-way configuration are given in Section V.

### *B. Neural Components: The Kernel’s Organization, Generated*

This section introduces four neural components: the E-I population state (Eq. 4), the slow gain $\theta_t$ (Eq. 5), and the slow adaptation channel and homeostasis (Eq. 6). They do not enter the displacement update directly. Instead, they generate the three kinds of organization of the kernel: time scales, amplitudes, and gating, so that the neural content resides inside the equations and can be identified term by term within them.

**E-I population states.** Each particle maintains fast-layer E-I population variables $E$ and $I$, together with slow envelopes $E_s$ and $I_s$ ($E$ is updated first, and $I$ reads the updated $E$):

$$\begin{aligned} E &\leftarrow E + \frac{tanh(u - I) - E}{\tau_E}, & I &\leftarrow I + \frac{tanh(E) - I}{\tau_I} \\ E_s &\leftarrow E_s + \frac{tanh(u - I_s) - E_s}{\tau_s}, & I_s &\leftarrow I_s + \frac{tanh(E_s) - I_s}{\tau_s} \end{aligned} \quad (4)$$

This is a population-averaged model of the Wilson-Cowan lineage [1], and no individual-neuron simulation is performed. The drive u, equivalent to the injected current of a population model, is synthesized from three signals: the fitness rank within the population, the distance from the particle to l, and the population dispersion. The dimensions and ranges of these three drift with the problem instance, and their operating point is locked by the homeostasis of Eq. 6, so no numerical ranges are reported here. The values $\tau_E = 3$ and $\tau_I = 5$ are the fast-layer relaxation time scales, and $\tau_s$ is the time scale of the slow envelope, detailed in Table IV. These values give a relaxational spiral sink, whose characteristic period $P$ generates all governance time scales of Section III-C. The fast layer is a carrier of events rather than a rhythm generator.

**Forcing amplitude.** The forcing amplitude $A_t$ of Eq. 2 is given by the neural state:

$$A_t = |E - I| \cdot \theta_t, \quad \theta_t = 1 + 0.3 \cdot tanh(E_s) \in [0.7, 1.3] \quad (5)$$

The term $|E - I|$ places the exploration intensity under the control of the instantaneous excitatory-inhibitory balance, in the weak form of E/I balance: the amplitude is shaped by the neural state, without relying on the superiority of any particular balance value. The slow gain $\theta_t$ has a single site of action in the entire algorithm, namely the amplitude modulation in this equation, and its slow variation corresponds to the functional analogy of a modulatory gain that rises and falls with the population state.

**SFA channel.** The channel operates according to the LIF mechanism of the SFA model [27]. The accumulator $S$ is updated by events. When the fitness of the particle improves within a relative tolerance $\varepsilon = 10^{-6}$, $S$ leaks, $S \leftarrow S(1 - \beta_S)$. Otherwise, $S$ accumulates, $S \leftarrow S + \alpha_S$ . Here, $\alpha_S = 1/T_{SFA}$ is the accumulation per stagnated generation, and $\beta_S = 0.1/T_{SFA}$ is the leakage proportion per improved generation, both defined as in the previous work [12]. When $S > 1$, the particle is kicked along a Lévy unit direction with heavy-tail exponent $\beta_{Lévy}$=1.5, the step length is taken at the relative scale $S \cdot \sigma_e$, and $S$ is then reset. The key treatment in this paper is phase gating: the kick occurs only in the L phase, while in the H phase $S$ accumulates as usual but never triggers, with the pricing evidence given in Section IV-C. Exploration events are thereby confined to the exploration phase.

TABLE III
MAPPING OF NEURAL MECHANISMS (LEVEL A: STRUCTURAL ISOMORPHISM, LEVEL B: FUNCTIONAL ANALOGY)

| Component | Neural basis | Form | Level | Verification |
|---|---|---|---|---|
| SFA channel | Generic SFA model [27][28] | LIF with phase-gated triggering | A | Measured residence vs. derived value (Section IV-D), phase load-bearing (Section IV-C) |
| Homeostasis | Turrigiano synaptic homeostasis [31] | Eq. 6 | A | Operating point locked across problems (Eq. 6, structural) |
| E-I amplitude | E/I balance (weak form) | $A_t = \lvert E - I \rvert \cdot \theta_t$, Eq. 5 | B | Single site of action (Eqs. 2 and 5, structural) |
| Slow gain $\theta_t$ | Fast-slow decomposition analogy | $\theta_t = 1 + 0.3 \cdot tanh(E_s)$, Eq. 5 | B | Single site of action (structural) |
| Phase switching via $m(t)$ | CPG transition gating [29][30] | Inertial mass $m$ as a state variable in Eq. 1 | B | Distributional comparison of switching times (Section IV-D) |
| Trigger, refinement, and L/H phases | — (engineering components / generic actuators) | — | — | Ablation variants |

**Homeostasis.** The drive $u$ is normalized by Eq. 6:

$$u \leftarrow \frac{u}{h}, \qquad h \leftarrow h + \frac{RMS(u) - h}{\tau_s} \tag{6}$$

Where, $h$ is the homeostatic gain tracking the root mean square of the drive $u$, and $RMS(\cdot)$ denotes the root-mean-square operator. Eq. 6 normalizes $u$ to unit root mean square, so that its operating point upon entering the tanh nonlinearity of Eq. 4 is consistent across problems. This replaces manual calibration. Its biological counterpart is the homeostatic feedback of synaptic gain [31]. Table III summarizes the mapping of neural mechanisms.

## *C. The Governor: Endogenous Timing of the Shift*

Making the switching decision endogenous requires answering two sub-questions: what signal the kernel reads, and when that signal satisfies the criterion. The signal must be readable in real time and carry landscape information, and the criterion’s time scale must come from the kernel itself.

The signal is taken from the trajectory shape of the population dispersion. The dispersion, the mean distance of the population to its centroid, is a real-time readout of the search state: on smooth landscapes the population collapses monotonically, whereas on rugged landscapes the dispersion stays high or rebounds repeatedly. The escape trigger rate was once a candidate signal, but its values on the test cells do not vary with the landscape and cannot shoulder this duty. The dispersion, in contrast, is read every generation and adds no extra overhead.

The switching criterion is composed of four elements. (1) Minimum dwell time ($t_{min}$): no switch is permitted until the run has exceeded roughly one full escape-residence period, guarding against premature switching. (2) Relative collapse: the current dispersion falls below 20% of its all-time maximum, marking that the refinement phase is ripe. (3) Rebound veto: the current dispersion must not exceed 1.5 times the minimum dispersion within the recent $\tau_s$ generations. This separates sustained collapse from the transient shrinkage that occurs on rugged landscapes, and the separation is the source of the trigger’s landscape adaptivity. (4) One-way hold: when the conditions are not met, the phase state remains unchanged. A single run undergoes at most one phase transition, from which the piecewise stability of the system follows (Section III-A). Denote by $\Phi(t)$ the conjunction of elements (1)-(3) evaluated at generation $t$; with $m = 0$, the trigger fires and the phase switches once $\Phi(t)$ holds.

The time scale of the criterion cannot be specified externally, for otherwise the decision authority would still not belong to the kernel. All governance time scales of NeRSO are therefore derived from eigenvalue analysis of the E-I fast subsystem: linearizing the fast layer of Eq. 4 at its fixed point, where the slope of $tanh$ is approximately 1 near the operating point, yields the two-dimensional update matrix:

$$A = \begin{bmatrix} 1 - 1/\tau_E & -1/\tau_E \\ 1/\tau_I & 1 - 1/\tau_I \end{bmatrix} \tag{7}$$

Substituting $\tau_E$=3 and $\tau_I$=5 gives the eigenvalues $\lambda = 0.733 \pm 0.249i$. The modulus 0.775<1 confirms a relaxational spiral sink, with a decay of about 22.5% per step and a time constant of about 4 generations. The argument is 0.328 rad, so the characteristic period is $P$=2$\pi$/0.328≈19.2 generations.

Every temporal structure of the kernel is a multiple of the characteristic period $P$ , and the rationale of each multiple, including the standard 10:1 accumulation-to-leakage ratio of the SFA lineage, is given in Table IV.

TABLE IV
DERIVATION CHAIN OF THE TIME SCALES ($\tau_E$=3, $\tau_I$=5)

| Derived quantity | Value (generations) | Reason for the choice |
|---|---|---|
| Characteristic period $P$ | $P \approx 19.2$ | Natural fast-layer beat |
| Slow-envelope timescale $\tau_s$ | $1.5P \approx 28.8$ | Slower than fast layer, tracks the search |
| Escape dwell time $T_{SFA}$ | $5P \approx 95.8$ | Spans several periods, matches theta-gamma 4–9 ratio [32] |
| Minimum dwell time $t_{min}$ | $T_{SFA} \approx 95.8$ | One full adaptation-residence beat |

In periods, this window lies within the canonical theta-gamma nesting range, in which each slow theta cycle nests 4 to 9 fast gamma cycles [32]. The compatibility is not a derivation but grounds the design in nervous-system practice.

The temporal structure of the kernel is generated by the neural state and thereby becomes a testable statement: the measured median residence is 96.0 generations, in agreement with the derived value of 95.8 (Section IV-D). In the previous work, $T_{SFA} = 100$ was set by hand, and the derivation chain is the main theoretical advance of this paper. A governance claim also requires a control to stand: the fixed-schedule variant switches hard at 60% of the budget, with all other settings identical to NeRSO, and the distributional difference between the two switching-time regimes constitutes the test (Section IV-D).

### *D. Design Rationale and Validation*

The last question remaining is self-certification: every design decision corresponds to a requirement, a basis, and a test. Fairness first: the number of function evaluations per generation is the population size plus the re-evaluations triggered by escape events that generation. All variants run under the same function-evaluation budget, so cross-variant comparisons are immune to implementation differences. Table V organizes all key decisions by requirement, each test pointing to its experiment.

Parameters are divided into two classes by origin. The first class is given directly by analysis: $c$ and $a$ are jointly fixed by the carrier stability analysis, $w$ is taken from the working point of the spiral sink, and the four time scales come from the eigenvalue chain. The second class is fixed before the experiments and not tuned on the CEC2022 benchmark: $\tau_E=3$, $\tau_I=5$, the $\theta_t$ amplitude 0.3, the Lévy exponent $\beta_{Lévy}$ 1.5, and the tolerance $\varepsilon=10^{-6}$.

Among them, $\tau_E$ and $\tau_I$ are the only design decisions made before the analysis, setting the characteristic period and the spiral shape from which all subsequent time scales are derived. The amplitude of $\theta_t$, $\beta_{Lévy}$, and $\varepsilon$ follow the conventions [27]. The choice of the neighborhood size $K=7$ is supported by pricing evidence from [12]: ring-topology local competition brought significant benefit for the two predecessor algorithms (cognate with the niching idea [33]), whereas making $K$ adaptive adds a negligible increment (median 0.00 dex, benefit on only 1/24 cell) [12]. A fixed value is therefore adopted.

**Algorithm 1** The NeRSO main loop: a single loop in which only the kernel move differs between phases.

**Algorithm 1 NeRSO**

```
Require: objective f, evaluation budget F_max, population size N, and search domain [lb, ub]^D
initialize x, p, v ← 0, E, I, E_s, I_s ← 0, S ← 0, h, m ← 0, and derive all time scales (Table IV)
While evaluation count < F_max do
    ℓ ← ring-topology (K=7) local best   ▷ frozen topology
    update E, I, E_s, I_s by Eq. 4, A_t, θ_t by Eq. 5, normalize u by Eq. 6, and set σ_t ← σ_e·A_t
    If m=0 and Φ(t) then   ▷ trigger Φ: Section III-C
        m←1, v←0, and log the switch time   ▷ one-way, at most once
    End If
    If m = 0 then
        x ← position update by Eq. 2   ▷ L phase
    Else
        x ← position update by Eq. 3   ▷ H phase: the only branch
    End If
    x ← clip(x), evaluate each particle, and add to the count
    S ← accumulate or leak (improvement judged by tolerance ε)
    If S > 1 and m = 0 then
        escape along a unit Lévy direction with step S·σ_e, clip, and reset S ← 0   ▷ phase-gated
    End If
End While
Return best of p
```

## IV. RESULTS AND ANALYSIS

The experiments are conducted on the full CEC2022 benchmark. A cell is one function in one dimension, giving 12 functions × 2 dimensions = 24 cells, each with 30 independent runs and budgets of 200k (D=10) and 500k (D=20) function evaluations. The seeds, built from the run, function, and dimension indices, are shared by all algorithms within a cell, so every pairwise comparison is paired. The error is the best fitness value found minus the theoretical optimum, computed with the opfunu 1.0.1 library [34] and the Schwefel correction. All timings use one machine (Intel Core i7-13700F, 32 GB, CPU only). Cells where both parties reach an exactly zero median error, or whose thirty paired differences are all zero, are treated as Wilcoxon ties.

The evidence is organized in four parts: feasibility (Section IV-A: rankings, distributions, efficiency), necessity (Section IV-B: can a single static kernel cope with both landscapes), component pricing with verified inferences (Section IV-C), and the switching time as a falsifiable prediction plus the remaining three quantitative verifications (Section IV-D).

### *A. Performance, Ranking, and Efficiency*

Figure 1 summarizes median errors and ranks on all 24 cells for 6 algorithms: NeRSO, the H-phase-locked ablation NeRSO-H

TABLE V
DESIGN DECISIONS AND THEIR BASES

| Requirement | Decision | Rationale | Validation |
|---|---|---|---|
| The kernel must have an endogenous readable state | E-I population state (Eq. 4) | Explicit equations of the Wilson-Cowan lineage [1] | Switching time differentiates continuously with landscape (Section IV-D) |
| Switching authority must be endogenous | Four-element trigger | Dispersion readable in real time, escape rate lacks landscape discriminability | Switching-time distribution against clock control (Section IV-D) |
| Exploration and accuracy must be divided by phase | Gated escape and H-phase closed noise | Ablation pricing | Section IV-C (F9 dose; 12 cells significantly degraded, including 4 zero-baseline artifact cells; 3 cells with large-effect degradation) |
| Time scales must be self-consistent with the kernel | Full-chain derivation (Eq. 7) | Eigenvalue analysis | Measured dwell time of 96.0 generations (Section IV-D) |
| Scales must be safe | Dispersion floor and boundary truncation | Relative-scale semantics | Kick-scale check: the kick-to-dispersion ratio over 104,000 events falls in (1, 1.01] (Section IV-D) |
| Budget must be fair | Unified accounting by function evaluations | Protocol consistency | Per-variant evaluation counts (Section IV-A) |

(naming defined in Section IV-B), the predecessors AD-PSO and AD-SCA, the phenomenological representative NPDOA, and the DE-family baseline LSHADE [35], a long-standing top performer in the IEEE CEC competitions.

The smooth accuracy cells (F1, F3, F11) show a hierarchy: NeRSO and LSHADE alone reach machine precision in the first tier. NeRSO-H and AD-SCA fall in the near-floor band of $10^{-8}$–$10^{-14}$, AD-PSO lags to $10^{-6}$ on F11, 5 orders behind its predecessor sibling AD-SCA at $10^{-12}$, and NPDOA trails by over one order of magnitude already on F1.

On the rugged cell (F9), a stratification holds only at D=10: LSHADE reaches exact zero, NeRSO passes at $4.5×10^{-13}$, and AD-PSO and NPDOA sit in $10^2$–$10^3$, 15 orders of magnitude. At D=20 no variant passes (median $3.4×10^2$), a case unsolved for all rather than a failure of any one. Except for F9, this stratification is stable from D=10 to D=20: the tiers are a property of the landscape, which allows the ablations to be organized by landscape (Section IV-C). Table VI summarizes these within-family comparisons.

TABLE VI
WITHIN-FAMILY COMPARISON SUMMARY ($1×10^{-8}$ TIER)

| | NeRSO vs. NPDOA | NeRSO vs. AD-PSO | NeRSO vs. AD-SCA |
|---|---|---|---|
| Coverage | 7 vs. 2 | 7 vs. 5 | 7 vs. 6 |
| Wall-clock | 9.4 s vs. 47.6 s | 9.4 s vs. 6.0 s | 9.4 s vs. 17.7 s |
| Key cell (F9-D10) | $4.5×10^{-13}$ vs. $4.1×10^2$ | $4.5×10^{-13}$ vs. $3.6×10^2$ | $4.5×10^{-13}$ vs. $2.1×10^{-7}$ |
| Verdict | across-the-board superiority | broader coverage, conceding the smooth cells | better coverage, 1.9× faster wall-clock |

Under the average-rank measure (per-cell ranks in the rightmost columns of Figure 1), LSHADE leads at 1.77, followed by NeRSO-H (3.00), AD-PSO (3.04), and NeRSO (3.35), with NPDOA (4.79) and AD-SCA (5.04) last. The average rank of NeRSO is stable across dimensions (3.42 and 3.29). The pairwise Wilcoxon summary reads 19/5/0 against AD-SCA, 13/8/3 against NPDOA, and 6/5/13 against AD-PSO, the latter concentrated in the comfort zone of its designed landscape.

Beyond averages, Figures 2 and 3 give distribution-level evidence from two complementary views, adding plain PSO as the most naive baseline. Figure 2 shows quantile profiles: one median-error curve with the interquartile range (IQR) band per variant, functions grouped by landscape class on a shared axis. On smooth cells the bands hug the bottom edge, while on F9 the curves of AD-PSO and NPDOA rise above $10^2$, corroborating Figure 1.

Figure 3 converts the same experiments into run-level pass rates, the proportion of the 30 runs per cell with final error$≤10^{-8}$, annotated in the cells. Two cells invisible to the averages emerge. On F9-D10, NeRSO passes 18/30 (LSHADE 29/30, all remaining competitors 0/30): passing depends on whether the trajectory hits the right basin. On F5-D20, NeRSO scores 0/30 against 25/30 for LSHADE: this inertial-kernel specialty cell penalizes the L-phase residence, not search capability, as argued in Section IV-B. NeRSO is thus no all-round champion. Its position is the coverage-efficiency balance plane, made precise below.

For efficiency (Table VII), LSHADE leads in coverage and speed under three accuracy targets: $10^{-3}$ (engineering), $10^{-8}$ (research), $10^{-10}$ (extreme). Coverage counts cells whose median final error meets the target. Following the BBOB convention [36], the expected running time (ERT) is the mean over 30 runs of the evaluations until the threshold is first hit, counting misses as the budget, and the wall-clock is the ERT times the measured per-evaluation time. Lower is better.

NeRSO’s coverage is stable across tiers (7, 7, 7), whereas AD-PSO’s drops from 7 cells at the engineering tier to 5 at the research tier. With 7 cells and a 9.4 s wall-clock, NeRSO sits on the Pareto frontier, the widest-coverage, lowest-wall-clock point outside the DE family: 1.9× faster than AD-SCA, which covers one more cell, and two cells more than AD-PSO at a comparable wall-clock. Relative to NPDOA, coverage is 3.5× and wall-clock 20%. Under a 60-second budget, all 7 covered cells pass with a 6.4× margin.

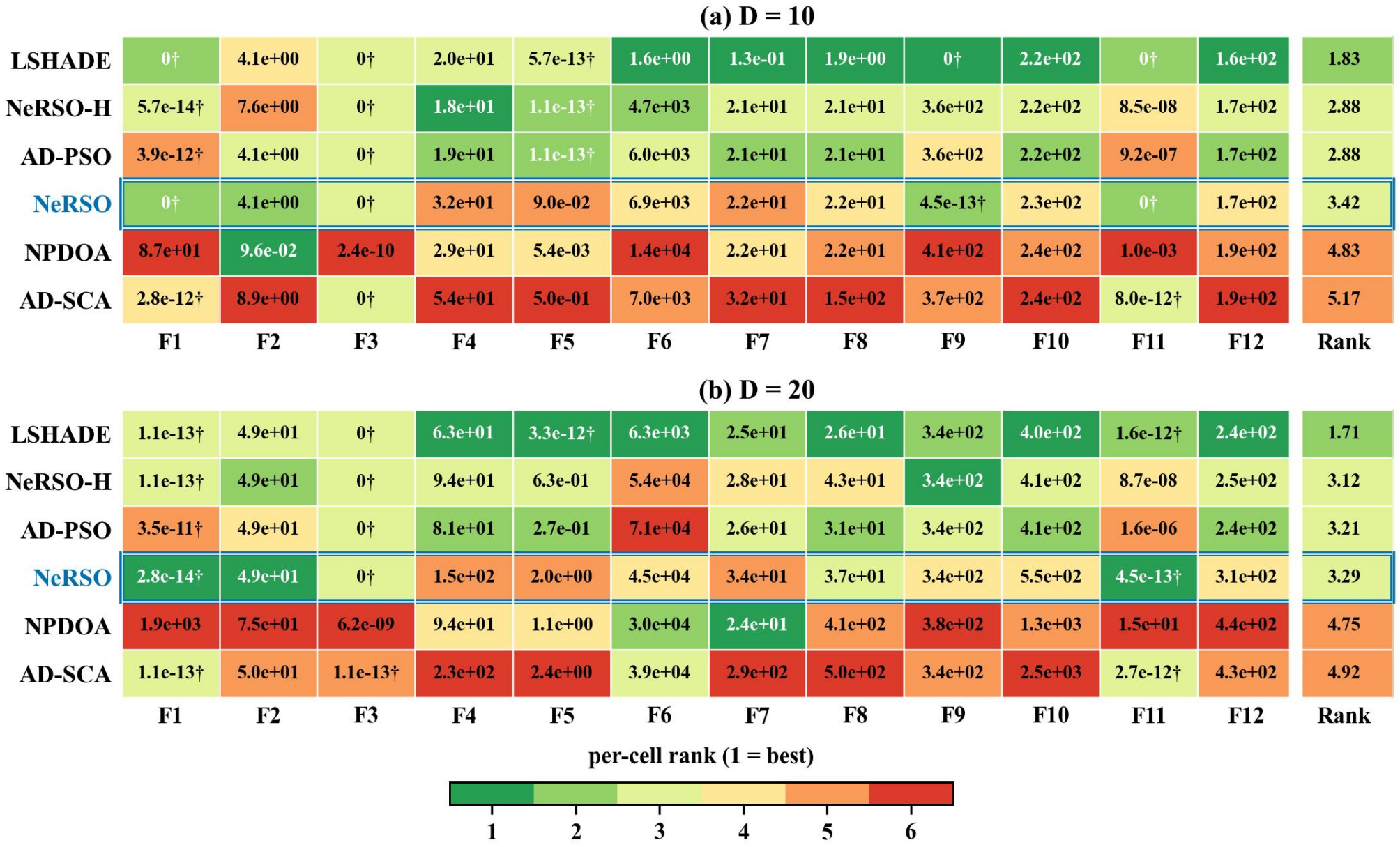

**(a) D = 10**

| | F1 | F2 | F3 | F4 | F5 | F6 | F7 | F8 | F9 | F10 | F11 | F12 | Rank |
|---|---|---|---|---|---|---|---|---|---|---|---|---|---|
| LSHADE | 0† | 4.1e+00 | 0† | 2.0e+01 | 5.7e-13† | 1.6e+00 | 1.3e-01 | 1.9e+00 | 0† | 2.2e+02 | 0† | 1.6e+02 | 1.83 |
| NeRSO-H | 5.7e-14† | 7.6e+00 | 0† | 1.8e+01 | 1.1e-13† | 4.7e+03 | 2.1e+01 | 2.1e+01 | 3.6e+02 | 2.2e+02 | 8.5e-08 | 1.7e+02 | 2.88 |
| AD-PSO | 3.9e-12† | 4.1e+00 | 0† | 1.9e+01 | 1.1e-13† | 6.0e+03 | 2.1e+01 | 2.1e+01 | 3.6e+02 | 2.2e+02 | 9.2e-07 | 1.7e+02 | 2.88 |
| NeRSO | 0† | 4.1e+00 | 0† | 3.2e+01 | 9.0e-02 | 6.9e+03 | 2.2e+01 | 2.2e+01 | 4.5e-13† | 2.3e+02 | 0† | 1.7e+02 | 3.42 |
| NPDOA | 8.7e+01 | 9.6e-02 | 2.4e-10 | 2.9e+01 | 5.4e-03 | 1.4e+04 | 2.2e+01 | 2.2e+01 | 4.1e+02 | 2.4e+02 | 1.0e-03 | 1.9e+02 | 4.83 |
| AD-SCA | 2.8e-12† | 8.9e+00 | 0† | 5.4e+01 | 5.0e-01 | 7.0e+03 | 3.2e+01 | 1.5e+02 | 3.7e+02 | 2.4e+02 | 8.0e-12† | 1.9e+02 | 5.17 |

**(b) D = 20**

| | F1 | F2 | F3 | F4 | F5 | F6 | F7 | F8 | F9 | F10 | F11 | F12 | Rank |
|---|---|---|---|---|---|---|---|---|---|---|---|---|---|
| LSHADE | 1.1e-13† | 4.9e+01 | 0† | 6.3e+01 | 3.3e-12† | 6.3e+03 | 2.5e+01 | 2.6e+01 | 3.4e+02 | 4.0e+02 | 1.6e-12† | 2.4e+02 | 1.71 |
| NeRSO-H | 1.1e-13† | 4.9e+01 | 0† | 9.4e+01 | 6.3e-01 | 5.4e+04 | 2.8e+01 | 4.3e+01 | 3.4e+02 | 4.1e+02 | 8.7e-08 | 2.5e+02 | 3.12 |
| AD-PSO | 3.5e-11† | 4.9e+01 | 0† | 8.1e+01 | 2.7e-01 | 7.1e+04 | 2.6e+01 | 3.1e+01 | 3.4e+02 | 4.1e+02 | 1.6e-06 | 2.4e+02 | 3.21 |
| NeRSO | 2.8e-14† | 4.9e+01 | 0† | 1.5e+02 | 2.0e+00 | 4.5e+04 | 3.4e+01 | 3.7e+01 | 3.4e+02 | 5.5e+02 | 4.5e-13† | 3.1e+02 | 3.29 |
| NPDOA | 1.9e+03 | 7.5e+01 | 6.2e-09 | 9.4e+01 | 1.1e+00 | 3.0e+04 | 2.4e+01 | 4.1e+02 | 3.8e+02 | 1.3e+03 | 1.5e+01 | 4.4e+02 | 4.75 |
| AD-SCA | 1.1e-13† | 5.0e+01 | 1.1e-13† | 2.3e+02 | 2.4e+00 | 3.9e+04 | 2.9e+02 | 5.0e+02 | 3.4e+02 | 2.5e+03 | 2.7e-12† | 4.3e+02 | 4.92 |

**Fig. 1.** Per-cell median errors and ranks of the 6 representative variants on all 24 cells (12 functions × 2 dimensions). The rightmost columns give per-dimension average ranks.

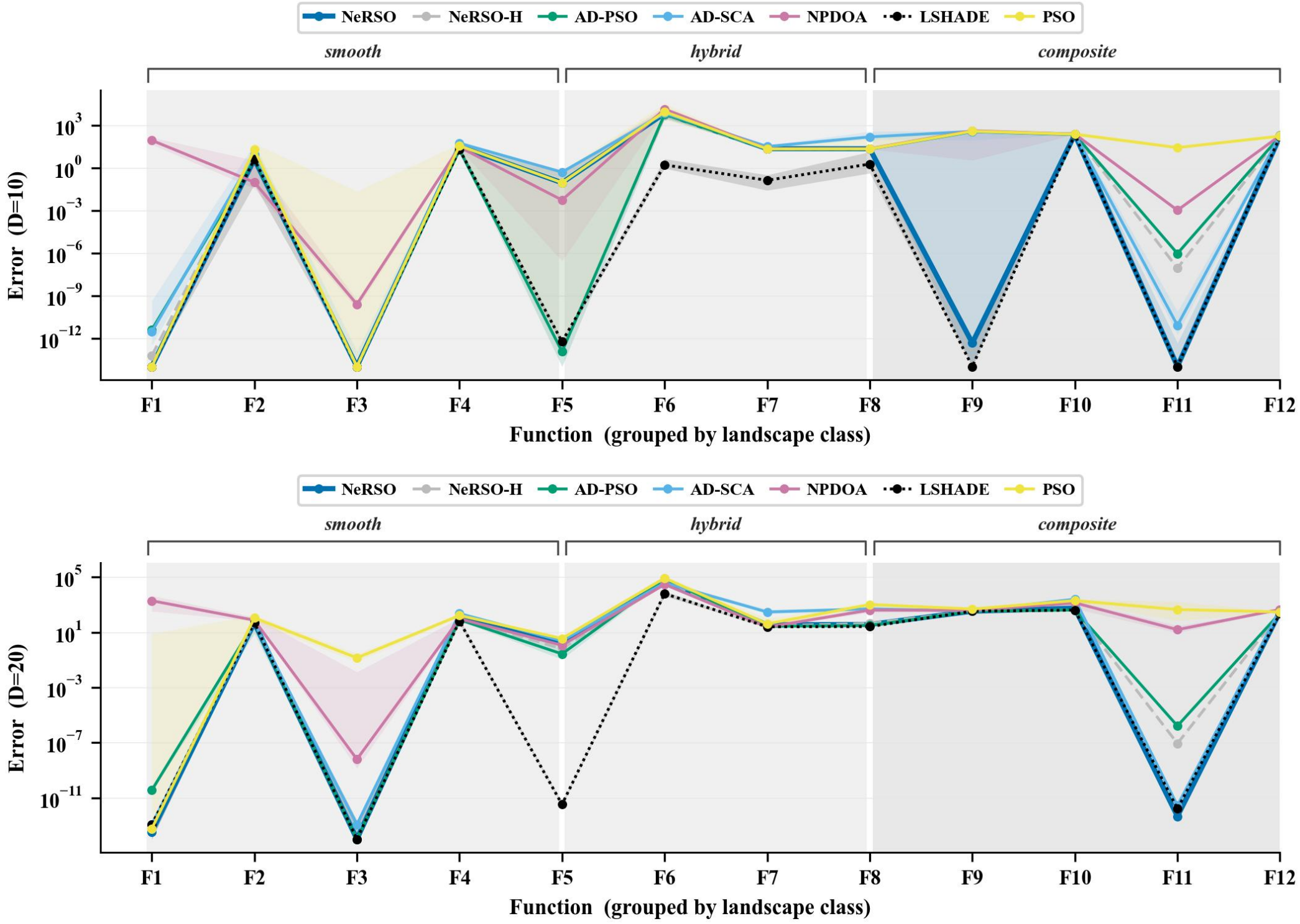

**Fig. 2.** Quantile profiles of the seven variants on CEC2022: median error (line) with IQR band over 30 runs, functions grouped by landscape class. D=10 (top) and D=20 (bottom). PSO is added as the plainest baseline reference.

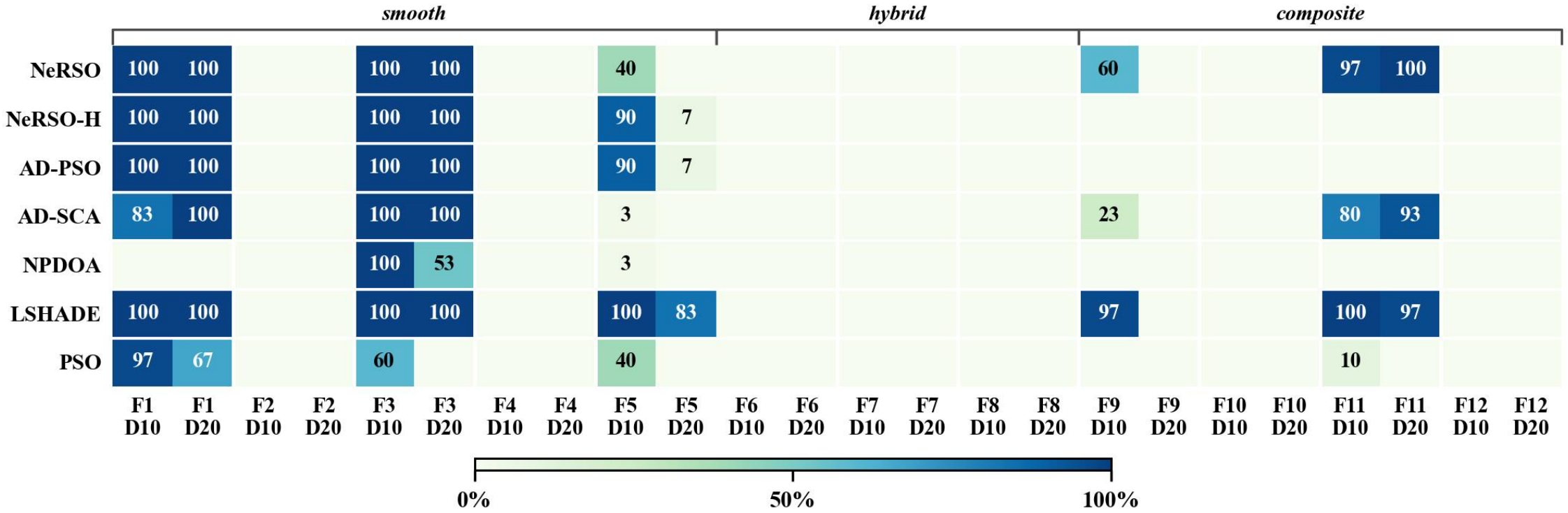

**Fig. 3.** Run-level pass rate (final error$\leq 10^{-8}$) over 30 runs per cell, with rows as variants and columns as the 24 cells ordered by landscape class. What average ranks conceal is visible here: on F9-D10 NeRSO passes 18/30 runs (LSHADE 29/30, and all other competitors 0/30), while on F5-D20 NeRSO passes 0/30 against 25/30 for LSHADE.

TABLE VII
Tier-Wise Pareto Across Three Accuracy Tiers (Coverage: Number of Cells Whose Median Error Meets the Target, ERT: BBOB Convention, Misses Recorded as the Budget, in kFE. Wall-Clock: ERT × SPF (s), SPF Being the Measured Seconds per Function Evaluation)

| Algorithm | $10^{-3}$ tier (engineering accuracy) | | | $10^{-8}$ tier (research accuracy) | | | $10^{-10}$ tier (stringent accuracy) | | |
| --- | --- | --- | --- | --- | --- | --- | --- | --- | --- |
| | **Coverage** | **ERT** | **Wall-clock** | **Coverage** | **ERT** | **Wall-clock** | **Coverage** | **ERT** | **Wall-clock** |
| LSHADE | 9 | 93 | 12.1 | 9 | 100 | 13.1 | 9 | 103 | 13.5 |
| NeRSO | 7 | 137 | 8.8 | 7 | 146 | 9.4 | 7 | 149 | 9.6 |
| AD-SCA | 6 | 115 | 11.4 | 6 | 178 | 17.7 | 6 | 206 | 20.5 |
| AD-PSO | 7 | 59 | 6.0 | 5 | 60 | 6.0 | 5 | 101 | 10.3 |
| PSO | 3 | 89 | 8.9 | 3 | 92 | 9.2 | 3 | 93 | 9.4 |
| wDecay | 2 | 121 | 12.0 | 2 | 126 | 12.5 | 2 | 127 | 12.6 |
| NPDOA | 2 | 122 | 17.0 | 2 | 342 | 47.6 | 0 | — | — |
| SCA | 0 | — | — | 0 | — | — | 0 | — | — |

## *B. No Static Kernel Succeeds on Both Landscape Types*

Section IV-A shows feasibility, and this section turns to necessity. The NFL theorem [13] denies a universally dominant single static kernel, leaving an empirical question: can any static kernel pass both deep and rugged landscapes? The average-rank sense asks who is stronger overall, the worst-case sense asks whether an accident awaits in deployment, and under an unknown landscape the latter is closer to the design goal: a catastrophic cell costs mission failure, a smooth cell at most one tier in rank. The two champions differ, and NeRSO’s trade-off lies between them.

The tests use ablation variants of the same implementation, differing only in construction parameters: NeRSO-L (L phase locked), NeRSO-H (H phase locked), NeRSO-clock (switching fixed at 60% of the budget), NeRSO-noEsc (escape channel off), NeRSO-Hnoise (noise reopened in the H phase), NeRSO-H-noEsc (H locked with escape off, the attribution variant), and NeRSO-fullEsc (escape triggered at all times). The first three are discussed here, and the rest star in Section IV-C.

The worst case comes first (Figure 4). F1 (D=10) is the depth trap: NeRSO-L stalls at $6.6 \times 10^{-3}$, the first-order structure unable to carry the population into precision refinement. F9 (D=10) is the ruggedness trap: NeRSO-H stalls at $3.6 \times 10^{2}$, the kernel’s intrinsic level without L-phase support, identical to the AD-PSO median. NeRSO-L barely holds on F9 with median 0.35, sustaining search without precision. NeRSO passes both cells at $4.5 \times 10^{-13}$, while NeRSO-clock stalls at $2.1 \times 10^{-7}$ on F9: among the variants, only the phase-gated one reaches the floor.

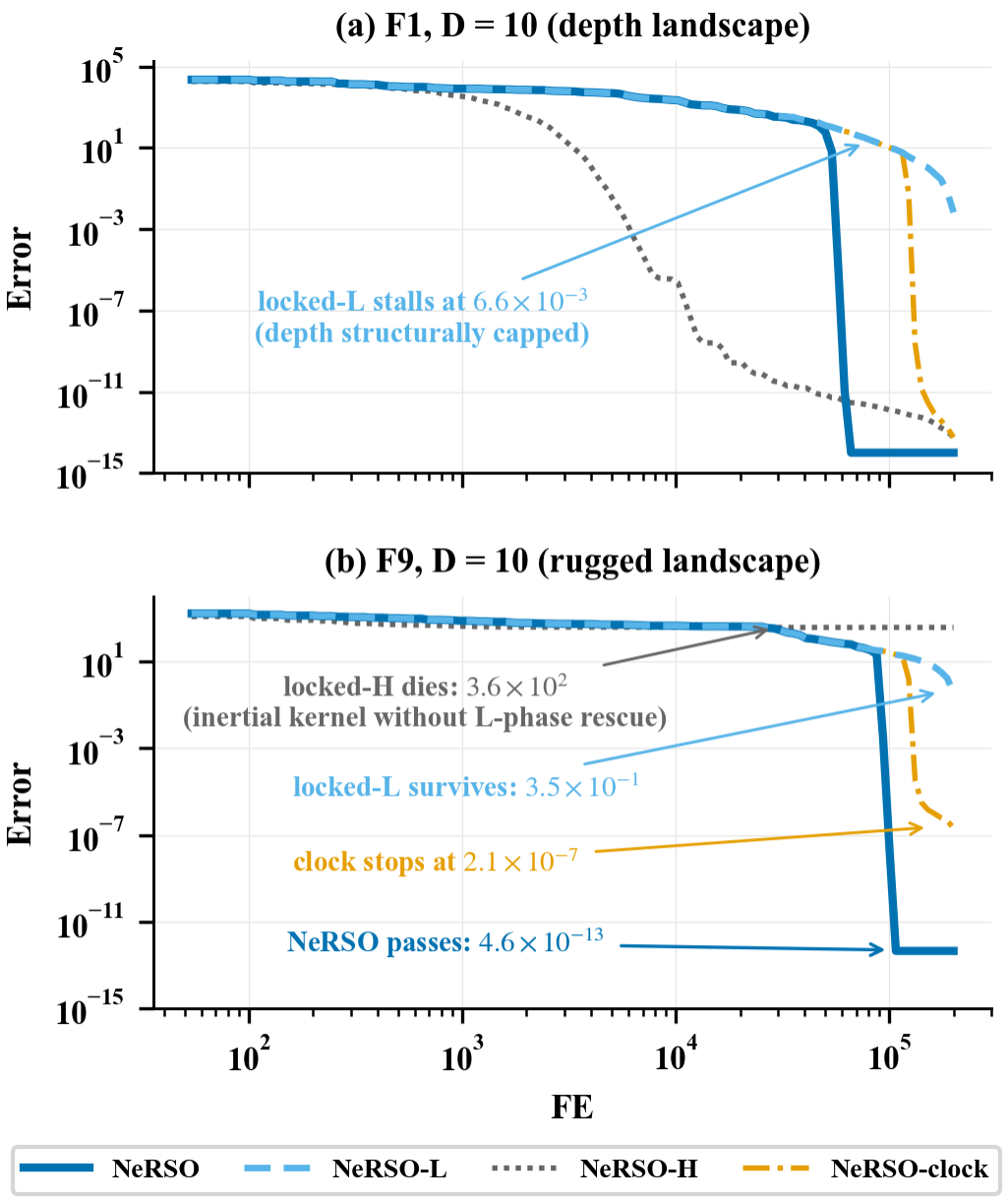

**Fig. 4.** Convergence of the four variants on F1 and F9 at D=10, with the median error over 30 runs. Locked-L dies on depth, locked-H dies on ruggedness, and NeRSO survives both.

Under the average-rank measure, the per-cell Wilcoxon summary reads 22/2/0 against NeRSO-L, 8/12/4 against NeRSO-clock, and 5/8/11 against NeRSO-H. The last set composes the average champion of Section IV-A: the 11 winning cells of NeRSO-H lie almost all on smooth and mixed cells, so it leads on average while failing on F9 by 15 orders of magnitude. Side by side, NeRSO pays a “premium” of about 0.35 in average rank (3.35 vs. 3.00) for immunity to catastrophic cells, while NeRSO-H pays none and ranks higher elsewhere at the price of the F9 catastrophe. Which exchange is worthwhile is a question of risk attitude toward unknown landscapes, argued systematically in Section V.

The premium can be audited item by item, the trigger’s conservative judgment visible throughout. On F6 (D=10), NeRSO-clock leads by 0.51 dex: the basin structure could have benefited from the H-phase kicks, but the trigger did not switch, the direct cost of conservatism. On F5 (D=10), the inertial-kernel specialty cell, NeRSO lags by 11.9 dex: the inertial kernel converges to $1.1 \times 10^{-13}$ from the outset, and any L-phase-first schedule gives up that depth. Both results mark the lower bound of state gating. At run level on F5-D20, NeRSO passes 0/30, NeRSO-H 2/30, LSHADE 25/30: the strict tier is equally harsh to all switching configurations, the gap arising from the L-phase residence cost, not search capability.

## *C. Component Pricing and the Inference It Validates*

Section IV-B establishes the necessity of switching, and this section prices the components. The per-cell heatmap of Figure 5 prices all 7 variants. Each cell is the change in median error of a variant relative to NeRSO, in dex ($\log_{10}$ of the ratio, positive meaning degradation). Cells where NeRSO hits exactly zero are precision artifacts, marked † and excluded from pricing. The 7 rows form three groups, mode level, part level, and predecessor control, read in that order below, answering who bears the load and whether the pricing itself is credible.

**Mode level: the cost of switching is distributed in landscape blocks.** The three rows unfold the two-cell death of Section IV-B into the full spectrum. NeRSO-L degrades over the deep cells: both dimensions of F1, F3, and F11 are lost (F1-D20 and F11-D20 by +11 to +12 dex, the two-dimension exact-zero cells † artifacts), with F9-D10 at +11.9 dex, surviving but losing precision. NeRSO-H degrades almost only on F9-D10 (+14.9 dex), its dual the −11.9 dex on F5-D10. The red-blue maps match the structural causes of death one-to-one: the first-order kernel dies on depth, the second-order on ruggedness. The clock row has no structural cause of death, scattering moderate costs (+5.7 on F9-D10, +5.3 on F11-D20, −0.5 on F6-D10). The benefit of state gating over fixed scheduling reads out from these three rows.

**Part level: the value of the channel is decided by the phase it resides in.** The three part-level rows triangulate the escape channel. The first row prices the whole channel: 20 of 24 cells show no significant difference, 4 degrade slightly, and only F9-D10 bears +14.9 dex, a profile of about 15 orders of magnitude on rugged landscapes and nearly nothing elsewhere. Unlike the broad-spectrum pricing on the pure oscillatory carrier (median +0.9 dex in [12]), this shows the value distribution to be set by the carrier’s regime structure, not portable across carriers. The second row prices the noise location: NeRSO-Hnoise degrades 12 cells significantly and improves 3 (improvements without substantial effect, 4 zero-baseline degradations excluded), the large effects falling exactly on F1-D20 (+7.1 dex), F9-D10 (+9.0 dex), and F11-D20 (+8.6 dex), all cells whose final convergence stage runs in the H phase. Noise damage lands precisely in the refinement phase’s remit. The third row assigns the blame for the F9 death: NeRSO-H-noEsc reproduces exactly the +14.9 dex of full removal, so the failure belongs to the inertial kernel itself, whatever the escape configuration. Read together, a design inference surfaces: H-phase kicks are priced as a pure burden, so removing them should improve F9 and F11 without harming the rest.

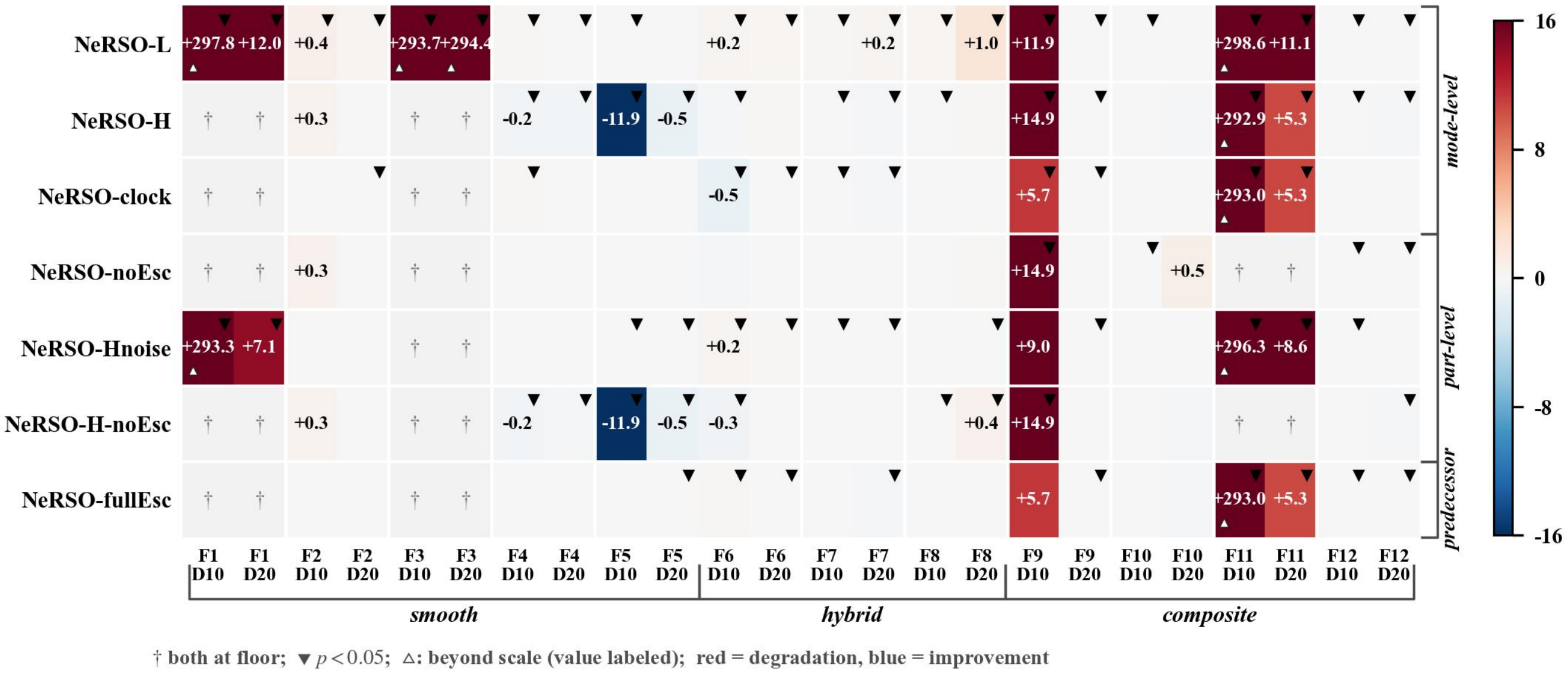

**Fig. 5.** Component pricing heatmap: per-cell median-error change (dex) of the 7 variants relative to NeRSO. Rows=variants, grouped into mode-level (locked-L, locked-H, clock), part-level (−escape, +H noise, H−escape), and predecessor (full escape). Columns=24 cells ordered by landscape class (smooth F1–F5, hybrid F6–F8, composite F9–F12). Red=degradation, blue=improvement. Cells with paired Wilcoxon $p<0.05$ are marked with a black triangle, and † marks cells where both medians sit at the statistical floor ($10^{-10}$).

**Predecessor control: one-to-one verification of the inference.** NeRSO-fullEsc differs from NeRSO only in gating. The measurement agrees: improvements fall exactly on the named cells, F9-D10 from $2.1×10^{-7}$ to $4.5×10^{-13}$ (5.67 dex) and F11-D20 from $9.0×10^{-8}$ to $4.5×10^{-13}$, the remaining tally 5 wins, 16 ties, 3 losses. It also holds at the run level: on F11-D10 the gated version passes 29/30 and the full-time escape version 0/30. The clock row shows an almost identical degradation on this cell (+5.3 dex), corroborating that kicks persist inside the H phase there, an independent echo of the part-level reading. Figure 6(f) redraws the dose relation of the five configurations on F9-D10.

In summary, the pricing dissection gives the cost distribution of switching at the mode level, the value and cause of death of each component at the part level, and its predictive power at the predecessor control, answering who bears the load and whether the pricing itself is credible.

## *D. The Switching Time on Trial, and the Mapping Verified*

Section IV-C answers value allocation, and this section hands the central question to the data: who decides the switching timing. An endogenous decision should vary with the landscape, an external schedule should be constant, and the two mechanisms give distinguishable distributions, which is what makes them scientific predictions rather than engineering details. The verification uses the instrumented batch of NeRSO proper (the gated version): 3 seeds per cell, 72 runs. Under the same seeds, the first switching times of the gated version and of the predecessor full-time-escape configuration coincide one by one, since the timing is fixed by the pre-switch dispersion trajectory and independent of gating. The distribution is therefore the behavior of NeRSO proper.

The four predictions form the minimal complete test set for the kernel-growth claim. The residence time tests that time scales are generated by the kernel, the switching time tests the central question itself, the firing rhythm tests the fidelity of the borrowed SFA mechanism, and the kick scale tests the safety of the relative-scale semantics. All four were registered before the experiments (Table VIII), and Figure 6 gives each its most direct evidence, panel by panel. The switching time is examined first.

Figure 6(b) gives the intuitive picture. On F1 (D=10) dispersion collapses monotonically, the criterion is met at about one quarter of the budget, and the error enters spiral refinement. On F9 (D=10) the dispersion stays high and rebounds, the rebound veto holds, and the switch is deferred past half the budget. Same criterion, same parameters: the timing follows the shape of the trajectory.

The per-run switching times on all 24 cells (Figure 6(d)) differentiate continuously between 1.3% and 95.5% of the budget and cluster by landscape. F4 in both dimensions and F5 and F10 at D=20 switch before 8% (medians 3.6%, 3.0%, 3.4%). F1, F3, F5, and F10 at D=10, with F7, F8, and F11, fall between 20% and 48%. F2 (52–59%), F6 (61–91%), F9 (59–61%), and F12 (64–67%) defer past half. The clock variant lands at exactly 60% in all 48 runs without exception, a structural contrast at the distributional level. Two runs never switch (one each on F6-D10 and F7-D10, crossed at the top of the figure): their dispersion never satisfies the sustained-collapse criterion, a conservative judgment rather than a missing record, excluded from the range above.

The clock lead on F6-D10 (Section IV-B, 0.51 dex) and the unswitched run above are two measures of the same event: the trigger chose conservatism there, and the cost is the clock variant’s excess. State gating thereby carries a measurable error rate in landscape classification, while the allocation of the advantage budget to the right landscapes gains positive evidence.

The remaining three predictions each have their panel. (1) Residence time (Figure 6(c)): the median firing interval across all runs is 96.0 generations, matching the derived 95.8 (nearly 104,000 events). (2) Firing rhythm (Figure 6(e)): the Fano factor, the variance-to-mean ratio of counts in a window, reads 2.19 in median (100-generation non-overlapping windows in the L phase, mean count above 0.5), with no power-law tail. Near 0 would mean a regular beat, near 1 a Poisson process, well above 1 bursting: the firing is neither alarm clock nor synchronized discharge. (3) Kick scale: over about 104,000 events, the kick-to-dispersion ratio falls in (1, 1.01]. Under gating all kicks occur in the L phase above the dispersion floor, and none in the floor regime (34.2% of recorded generations), so the relative-scale semantics holds identically by construction. Table VIII summarizes them.

By now, all components of the kernel-growth claim, namely time scales generated by the kernel, amplitudes shaped by the neural state, phase gating supported by pricing, and switching timing decided by the search itself, have received quantitative verification. Section V discusses the laws formed by these results and their boundaries of applicability.

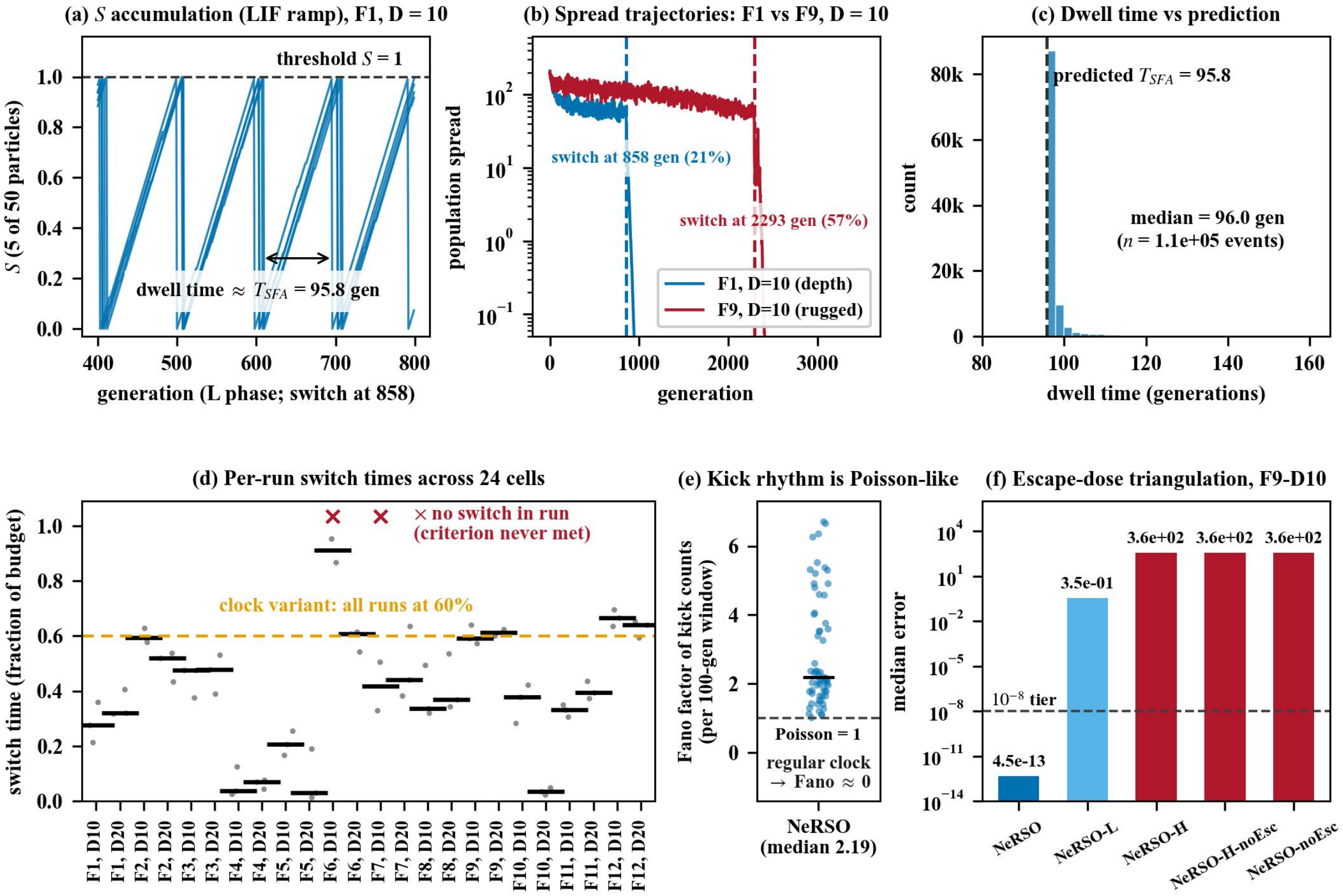

**Fig. 6.** Mapping verification. (a) $S$ accumulation of a single run (LIF ramp, before the switch). (b) Spread trajectories of two representative runs (F1 and F9, D=10) with switch points. (c) Dwell-time distribution against the predicted 95.8 generations. (d) Per-run switch times across 24 cells, the clock arm fixed at 0.60, and the two runs that never switched marked with crosses on top. (e) Fano factors against the Poisson reference. (f) The escape-dose triangulation on F9 (D=10).

TABLE VIII
CONSISTENCY VERIFICATION OF THE NEURAL MAPPING

| Prediction | Source | Plain reading | Measurement | Verdict |
| --- | --- | --- | --- | --- |
| Dwell time $\approx T_{SFA} \approx 95.8$ generations | Eq. 7 derivation chain | The channel fires once after roughly a hundred stagnant generations | Median 96.0 generations (104,000 events) | Fulfilled |
| Switching time differentiates by landscape, clock constant at 0.60 | Switching-timing prediction (registered before experiments) | The switching time changes with the terrain rather than with the fixed budget | 1.3%–95.5% continuous differentiation, clock 48/48 at 0.60 | Fulfilled |
| Firing-rhythm Fano factor of order $O(1)$ | SFA lineage | The firing is neither regular nor synchronous | Population Fano factor, median 2.19 (100-generation windows, L phase, mean count above 0.5), no power-law tail | Fulfilled |
| Kick step no smaller than the population dispersion | Relative-scale semantics ($\sigma_e$ construction of Eq. 2) | The kick step is constantly 1 to 1.01 times the population dispersion | Kick-to-dispersion ratio over 104,000 events in (1, 1.01], all kicks in the L phase above the floor, none in the floor regime (34.2% of generations) | Fulfilled |

Note: All four statistics are based on the 72 instrumented runs over all 24 cells (12 functions × 2 dimensions). For the Fano factor, the counting window is 100 generations, non-overlapping and falling in the L phase, and only windows with a mean firing count above 0.5 are counted. The “floor regime” refers to the state in which the population dispersion has contracted to its time-varying lower limit (the floor term in the ambient scale of Eq. 2).

# V. DISCUSSION

## *A. The Law: Kernel Dynamics Governs Component Value*

The evidence of this paper supports two interconnected laws.

(1) The channel-value law: the pricing of the same slow adaptation channel is determined by the dynamical regime of the carrier. In the exploration phase it is load-bearing, its removal cost on F9 being 15 orders of magnitude. In the refinement phase it is a burden: two configurations without the rescue of the L phase reproduce the same disaster on F9, and the kicks of the H phase introduce a considerable precision loss on F11. The previous work established a regularity of the same form at the cross-algorithm scale, and this paper advances it to the two regimes within a single algorithm, completing a cross-study replication on F6-D20 with the identical value of −0.04 dex. The core-dependence of channel value is thereby upgraded from an empirical statement to a structural property: whoever provides stability prescribes the value of the intervention.

(2) The governance law: exploration events should be confined to the exploration phase. Phase gating is not an engineering preference but the expression of the first law at the control layer: superimposing exploratory perturbations on a self-stabilizing refinement phase is a mismatch between bandwidth and object. The cybernetic reading is noted only as a synthesizing framework: the actuation strength of a controller should match the time scale of the controlled object, and the two phases instantiate this common sense on first-order and second-order objects.

## *B. Average Performance and Worst Case*

The conclusion of Section IV-B leaves an open judgment: which side of the trade is worthwhile depends on which measure deserves more trust. This section argues the two methodological questions behind that judgment: why the average measure misleads here, and how the two measures should coexist.

Consider first the structural bias. Among the 24 cells of CEC2022, most are smooth or hybrid, where deep convergence is the passing condition, exactly the native duty of the second-order inertial kernel. NeRSO-H invests its entire budget in this class, so its average dominance is a structural necessity, unrelated to merit. The run-level evidence is sharper: its F5-D10 pass rate of 27/30 (12/30 for NeRSO) shrinks to 2/30 at $D=20$. The advantage of the average champion collapses with dimension and is no more stable at the run level than the switching configuration.

Consider next the insensitivity to risk structure. Averaged over 24 cells, the 15-order-of-magnitude failure on F9 costs only about 0.2 in rank. The average measure treats the failure at $3.6×10^{2}$ and the success at $4.5×10^{-13}$ nearly symmetrically, whereas deployment risk is highly asymmetric: a catastrophic cell costs mission failure, a smooth cell at most one tier in rank. For unknown landscapes, the worst case is closer to the design goal than the expectation. The 6/5/13 record of the predecessor against NeRSO (Section IV-A) is isomorphic evidence: AD-PSO’s winning cells lie almost entirely in the comfort zone of the average measure, and the predecessor work is not negated under it.

Finally, the lead of the variants marks the boundary of the problem. If a locked kernel could become the first choice by average dominance alone, the switching problem would vanish from the average measure, and the existence of switching (Section IV-B) could not even be formulated in its language. This paper therefore selects the algorithm under the worst-case measure while preserving the average champion within the ablation system. Both measures stay in the table, each applicable to its own questions.

## *C. Practical Notes*

This paper is an early work along the path of neurodynamic meta-optimization, and the following notes from the development process are offered as references: they mark the concrete forms of this implementation, are not necessarily universal, and on the phenomena behind some of them this paper draws no conclusions.

First, the reachability of regime switching. The two-way configuration produces a self-excited limit cycle with a period of about 124 generations under the parameters of this paper: the intervention of the refinement phase raises the dispersion, the trigger misreads this rise as a collapse failure and switches back, and the system sustains oscillation between the two regimes. This paper accordingly adopts one-way switching. Whether this treatment is necessary depends on whether the back-switching criterion can be decoupled from the perturbation caused by the intervention. A back-switching design is not necessarily infeasible, but its criterion requires a stronger structure than the one-way case, which this paper does not explore further.

Second, the carrier-dependence of component pricing. The escape channel shows a broad-spectrum load-bearing profile on the pure oscillatory carrier (median removal cost +0.9 dex) and degenerates into a sharp load-bearing profile on a single landscape on the switching carrier (median +0.009). The experience of this paper is that the same component must be re-priced on a new carrier, and the lineage of transplantation is no warrant for inheriting the pricing.

Third, the statistical treatment of floor cells. Cells in which both parties reach exact zero can produce formal significance in the Wilcoxon test, and such significance has no substantive meaning. The practice of this paper is to declare in the protocol that such cells are treated as ties (Section IV-A), preventing readers from interpreting spurious significance as evidence.

The common theme is one: mechanistic hypotheses need to be tested against their own experiments, and the tools for such testing, per-component ablation pricing and the distilled experience above, are provided and reusable. Which of these references will become common practice and which are specific to this paper is left for future work.

## *D. Limitations and Extrapolation*

The conclusions of this paper hold within 5 boundaries. (1) The benchmark consists of static, single-objective numerical functions with bound constraints, and the behavior under constraints, multiple objectives, and dynamic environments requires independent verification. (2) Only two regimes exist: the framework lets the inertial mass switch on $\{0, 1\}$, and higher-order and mixed-order kernels are future work. (3) The components marked Level B in the mapping table are functional analogies, and no claims beyond neural semantics are made for them in the table. (4) The wall-clock includes each algorithm’s own per-generation overhead. The evaluation interface is identical across algorithms, so the efficiency comparison is limited to same-machine implementations. (5) The basin sensitivity of exploration randomness. The pass rate of 18/30 of NeRSO on F9-D10 shows that passing still depends on whether the search trajectory enters the right basin, and the adaptive scheduling of the exploration intensity is a natural direction for follow-up.

The outlook unfolds at the methodological and application levels. At the methodological level: a continuous spectrum of the inertial mass and higher-order kernels, real neural recordings to constrain the kernel parameters and build a reverse interface with computational neuroscience, and deeper engagement with the gait-transition literature, where the question of when to switch is already explicit in neuroscience. This paper answers the problem side, and mechanism-side corroboration is left for future work.

At the application level, brain science research has unfolded in numerous fields, while the nourishment of optimization algorithms by neurodynamics has only just begun. As the first complete template along this path, NeRSO, with its efficiency profile, is ready for direct trial in settings where the evaluation budget is sensitive, such as structural optimization, scheduling, and hyperparameter search. Further afield, embodied agents in real environments continually face switches in the nature of the environment, namely the successive takeover by terrain, task phases, and dynamical constraints. The “when to switch” behavior pattern is structurally similar to the central question of this paper, and the experience of the state gating of this paper, as a reference implementation at the optimization layer, may perhaps offer a layer of reference for phase-switching decisions at larger scales.

## VI. CONCLUSION

This paper started from the question of who decides when an optimizer changes itself, and answered it by growing the kernel rather than grafting onto it: in a unified master equation, the inertial mass becomes a state variable, so that first-order exploration and second-order refinement become two switchable phases of one neural kernel, with all governance time scales derived from its eigenvalue analysis. NeRSO attains 3.5× the accuracy coverage of the phenomenological representative NPDOA at 20% of the wall-clock time. Every design decision is priced by ablation, the pricing-derived inferences are verified by controlled experiments, and the switching time, registered beforehand as a falsifiable prediction, differentiates with landscape between 1.3% and 95.5% of the budget against a fixed 60% clock. As the first kernel-level instance of neurodynamic meta-optimization, NeRSO is open-sourced as a template and a target. A nervous system has now grown a body of its own, and the timing of changing it is decided by the search itself. Future work will extend the inertial mass to a continuous spectrum and higher-order kernels, constrain kernel parameters with real neural recordings toward a reverse interface with computational neuroscience, and test the framework in budget-sensitive applications such as structural optimization, hyperparameter search, and the phase-switching decisions of embodied agents.

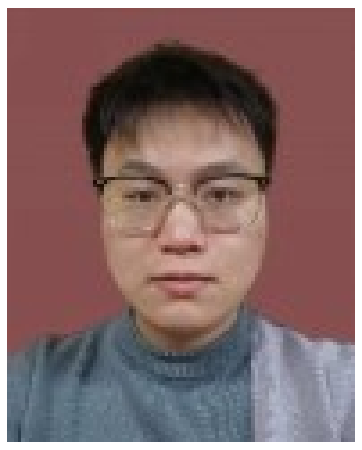

**Xu He**, (*Student Member, IEEE*), is with the School of Instrument Science and Engineering, Southeast University, Nanjing, China. He is pursuing a Ph.D. degree with the School of Instrument Science and Engineering of Southeast University. He has authored 12 JCR Q1/Q1 TOP papers as the first/co-first author. His research interests focus on AI, brain-inspired intelligence, and their applications in PNT and robotics. He is a student member of IEEE, CCF, & IOP.

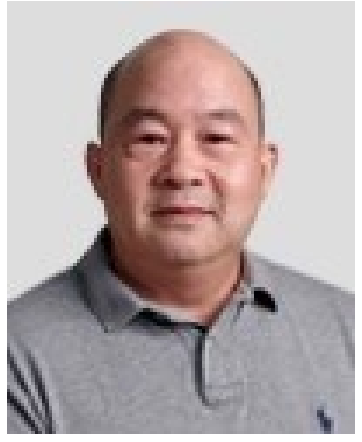

**Xiaolin Meng,** is with the School of Instrument Science and Engineering, Southeast University, Nanjing, China, as Chair Professor of Intelligent Mobility. He was a Professor of Intelligent Mobility and a Theme Leader of PNT technologies with the University of Nottingham, Nottingham, U.K., until May 2020. He has authored more than 400 publications and undertaken a research portfolio of more than £20 m. His research interests mainly include intelligent transportation systems and smart cities, CAV, structural health monitoring of large infrastructure, and precision agriculture/livestock farming.

Prof. Meng is the first-ever Professor of Intelligent Mobility in the UK. He is also the director of the China-UK Research Centre of Intelligent Mobility, Southeast University, China; and an Honorary Professor of Imperial College London, UK. He has been selected by the UK’s Research Council as Academic Fellow, and is a Fellow of the RIN and IET, and a Chartered Engineer (CEng) of the UK’s Engineering Council. He is the Executive Editor, Associate Editor, Guest Editor, Editor and Reviewer for over 30 important international journals. His research achievements have been featured in 16 special reports by Science and Technology Daily and BBC. He has served as the chairman of the Institute of Navigation (ION) session and received the ION Best Paper Award and the 2019 UK Engineer “Collaborate to Innovate” Award. He is the founder of the Sino-UK Geospatial Engineering Center and also the founder and chief scientist of UbiPOS UK LTD.

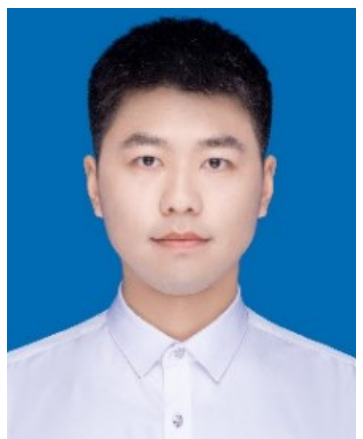

**Youdong Zhang,** (*Student Member, IEEE*), is with the School of Instrument Science and Technology, Southeast University, Nanjing, China. He is pursuing a Ph.D. degree with the School of Instrument Science and Engineering of Southeast University. He has authored/co-authored 6 JCR Q1/Q1 TOP papers. His research interests focus on brain-inspired PNT and brain-inspired intelligence.

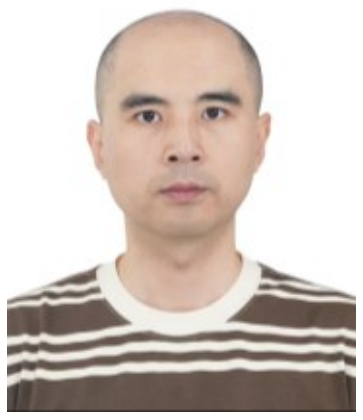

**Xiangdong An**, is with the School of Instrument Science and Engineering, Southeast University, Nanjing, China. He is currently a Professor with the School of Instrument Science and Engineering, Southeast University, Nanjing, China. He has authored or coauthored more than 50 research papers. His current research interests include GNSS positioning and attitude determination, multi-source sensor fusion for precise navigation, and AI-enhanced navigation.

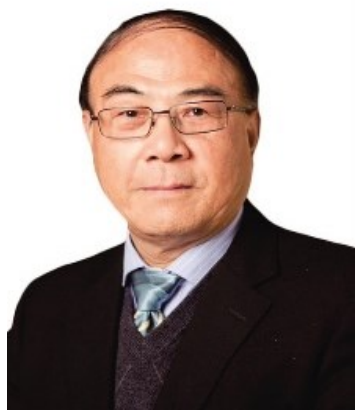

**Jingnan Liu,** is an Academician of the Chinese Academy of Engineering, former president of Wuhan University, the first chancellor of Duke Kunshan University, and director of the National Engineering Research Center for Satellite Positioning System, China. He has been engaged in the research of geodetic theories and applications, including national coordinate system establishment, GNSS technology, and software development, as well as large project implementation.

Academician Liu is also an Expert in geodesy, surveying engineering and intelligent PNT with a specialty in GNSS technology and applications. As an academic authority in the GNSS and PNT field, he has authored more than 150 publications and has been awarded more than 10 national or provincial prizes for progress in science and technology.